\documentclass[12pt]{article}
\usepackage{color, amsfonts,amssymb,amsmath,amsthm,graphicx}

\begin{document}

\title{ Probability models and electoral statistics }

\author{Valery N. Marachevsky \thanks{email: maraval@mail.ru} }

\date{}
%%%%%%%%%%%%%%%%%%%%% Publisher's Area please ignore %%%%%%%%%%%%%%%
%
%\catchline{}{}{}{}{}
%
%%%%%%%%%%%%%%%%%%%%%%%%%%%%%%%%%%%%%%%%%%%%%%%%%%%%%%%%%%%%%%%%%%%%

\maketitle

\begin{abstract}

The purpose of this study is to develop and test new probability
models, constructed using binomial distributions, on data from
specific voting to find theoretical distributions of voting results
in elections. As part of the study, new probability models are
developed for constructing  discrete distributions of means of the
number of voters who voted in one-percent intervals of votes for a
candidate and one-percent intervals of voter turnout. Within the
framework of the novel probability approach to constructing
theoretical distributions of voting results in elections, each
distribution is represented as a decomposition into a set of
distributions of means of the model, with each of the distributions
of means expressed through a separate binomial distribution. Within
the framework of the probability models, new theoretical formulas
are obtained for the distribution of means of the number of voters
who voted for a candidate in one-percent intervals of votes for a
candidate, the distribution of means of the number of voters who
voted in one-percent intervals of voter turnout and the distribution
of means of the number of voters who voted for a candidate in
one-percent intervals of voter turnout. Distributions in
one-percentage intervals of voter turnout are constructed using a
single set of distributions of means for all candidates. As part of
the study, the observed and theoretical distributions of voting
results in the gubernatorial elections in the Kemerovo Region, held
in September 2024, are constructed.   The results of voting for the
leading candidate in the Kemerovo Region are heterogeneous and
depend on voter turnout. In the cities of Kemerovo and Novokuznetsk,
voting for the leading candidate is homogeneous and does not depend
on turnout  over a wide range of voter turnout, while the voting
results in these cities differ in the percentage of votes for the
leading candidate. Theoretical distributions constructed within the
framework of probability models correspond to observed distributions
with good accuracy. The prospects of statistical research in the
analysis of voting results in elections are discussed. The
theoretical significance of the study is associated with the
introduction into scientific circulation of the developed
probability models constructed by making use of binomial
distributions. The practical significance of the presented study is
determined by the description of the methodology for the practical
application of the developed probability models in elections at
various levels.

\end{abstract}

\section{Introduction} The study of modern society is an object of
scientific knowledge and research, just like the laws of nature and
observable phenomena in modern science \\ \cite{Stat1, Brod1_eng,
Dub_eng}. An important component of modern physics is a
mathematical, probabilistic description based on relativistic
quantum field theory, non-relativistic quantum mechanics, and
statistical physics. Mathematical formulations of the laws of nature
are the basis of theoretical physics \cite{Buh, Mar2, MarSid}. At
the same time, some aspects of humanitarian studies and modern
society still do not have a rigorous mathematical description \\
\cite{France3, Brod2_eng}. However, it is the mathematical,
quantitative description of the observed processes that allows us to
build short-term and long-term forecasts, which is necessary for
effective planning of the development of modern society
\cite{Vol_eng, Win1}. The development of mathematical models and the
comparison of theoretical results with experiment and practice are
the basis for the quantitative description of observed processes in
nature and society.

One way to study modern society is to study voting in elections. The
main areas of research are the analysis of voting conditions
\cite{Treg_eng, Am1, Gen1, Vot1}, statistical distributions of
voting data in different countries, regions and cities
\cite{Scaling, Ah_eng, Churov_eng, France1, France2, Braz, Spain,
Pol, Sp1, Stat2}. At the same time, the applicability of
quantitative methods and specific mathematical models to the
analysis of voting data is investigated \\ \cite{Shum_eng, Por1_eng,
Por2_eng}, which is necessary to ensure the objectivity, scientific,
and practical significance of the results obtained
\cite{Pamfilova_eng, Dud_eng,  Borisov_eng}.

The analysis of election voting data is one of the promising areas
of research for the further development of applied mathematics and
statistics using methods of probability theory \cite{Poisson_eng,
Gnedenko_eng, Shiriaev_eng}. This paper introduces new probability
models for constructing theoretical distributions of voting results
in elections. In Part 2 of the paper, a new theoretical probability
model is introduced for finding the discrete distribution of the
number of voters who voted in one-percentage intervals of votes for
a candidate. Next, a new theoretical probability model is introduced
to find the discrete distribution of the number of voters of all
candidates in one-percent intervals of voter turnout and the
discrete distribution of the number of voters who voted for a
candidate in one-percent intervals of voter turnout. In the obtained
formulas, all discrete distributions for the number of voters who
voted are expressed in terms of binomial distributions. Part 3
discusses the comparison of the results of the introduced
theoretical probability models with the voting results in the 2024
gubernatorial elections in the Kaliningrad Region, Russia
\cite{Mar_eng}. A qualitative comparison of the obtained results
with the observed plateaus in the quantum Hall effect
\cite{Hall_eng} is carried out. Observed and theoretical
distributions of voting results in the 2024 gubernatorial elections
in the Kemerovo Region, Russia, are constructed. Part 4 formulates
the main conclusions of the work, the prospects of the developed
probability models in the analysis of voting results in elections
are discussed.

\section{Probability models}

Let us consider the distribution of the number of voters who voted
by the percentage of votes for a candidate in the elections and
construct a probability model of this distribution. For comparison
with the voting results, we will find the distribution of means of
the number of voters who voted in one-percent intervals of votes for
a candidate, where the parameter $m$ defines these intervals and
takes integer values from $0$ to $100$. The distribution of means of
the number of voters who voted for candidate $a$ in one-percent
intervals of votes for candidate $I_1^a(m)$ is constructed by
summing up over all precincts in the region:
\begin{gather}
I_1^a(m) = \sum_{k} H_k(m, N_k, p^{(a)}_k), \label{ras1}
\end{gather}
here the probability $p^{(a)}_k= N^a_k/N_k$, $N^a_k$ is the number
of voters who voted for candidate $a$ at the $k$-th precinct, $N_k$
is the total number of voters who voted at the $k$-th precinct, the
distribution of means from the $k$-th precinct $H_k(m, N_k,
p^{(a)}_k)$ is calculated for one-percent intervals of votes for the
candidate, in the formula (\ref{ras1}) the integer parameter $m \in
[0, \dots ,100]$ determines the intervals of the percentage of votes
for the candidate. The distribution of means of the number of voters
who voted for candidate $a$ (\ref{ras1}) satisfies the identity
\begin{gather}
\sum_{m=0}^{100} I_1^a(m) = \sum_{k} N^a_k . \label{sum1}
\end{gather}

Consider the calculation of the discrete distribution function
$H_k(m, N_k, p^{(a)}_k)$. Let us introduce the discrete binomial
distribution function $P(m, n, p) = C_n^m p^m q^{n-m}$, where $
C_n^m = n!/(m!(n-m)!)$ \cite{Gnedenko_eng, Shiriaev_eng}, and
express the discrete function $H_k(m, N_k, p^{(a)}_k)$, $m \in [0,
\dots, 100]$, through the binomial distribution function $P(m_1,
N_k, p^{(a)}_k)$, which takes values for integer $m_1 \in [0, \dots,
N_k]$. To do this, we split the interval $[0, N_k]$ into intervals
$[0, N_k/200]$, $[N_k/200 , N_k/200+ N_k/100]$, $\dots$ , $[N_k/200
+ N_k\cdot 99/100, N_k]$. The interval $[0, N_k/200]$ corresponds to
$m=0$, the interval $[N_k(1/200+(m-1)/100) , N_k(1/200+ m/100)]$
corresponds to the integer $ m \in [1, \dots, 99]$, $m=100$
corresponds to the interval $[N_k(1/200+99/100), N_k]$. The value of
the discrete function $H_k(m, N_k, p^{(a)}_k)$ for a selected $m$ is
equal to the expectation value of the binomial distribution function
$P(m_1, N_k, p^{(a)}_k)$ within the interval corresponding to the
selected integer value $m$.

Let's introduce the function $Q(x, N, p)$:
\begin{gather}
\begin{align}
Q(x, N, p) = &\sum_{m_1=1}^{N-1} m_1 P(m_1, N, p) \theta\Bigl(x -
m_1 + \frac{1}{2}\Bigr) \theta\Bigl(m_1 - x + \frac{1}{2}\Bigr)
\nonumber \\ &+2  N  P(N, N ,p) \theta\Bigl(x - N +
\frac{1}{2}\Bigr) \theta(N - x) ,
\end{align}
\end{gather}
where $\theta(x)$ is the Heaviside step function.

Let's define $X(m, N) \equiv \frac{N}{100}(\frac{1}{2} + m)$.  The
distribution $H_k(m, N, p)$ takes the following values:
\begin{gather} \label{Gk}
\begin{align}
&H_k(0, N, p) = \int_{0}^{X(0, N)} Q(x, N, p) dx , \nonumber \\
&H_k(m, N, p) = \int_{X(m-1, N)}^{X(m, N)} Q(x, N, p) dx , m \in [1, \dots , 99], \\
&H_k(100, N, p) = \int_{X(99, N)}^{N} Q(x, N, p) dx . \nonumber
\end{align}
\end{gather}
Thus, from the probability binomial distribution $\,$ $P(m_1, N_k,
p^{(a)}_k)$, which takes $N_k + 1$ discrete values for integer $m_1
\in [0, \dots, N_k]$, we obtain the distribution of means $H_k(m,
N_k, p^{(a)}_k)$, which takes $101$ discrete values for integer $m
\in [0, \dots,100]$.

Let us consider the distribution of the number of voters who voted
by the percentage of voter turnout in the elections and construct a
probability model for such distributions. By analogy with the
distribution (\ref{ras1}), the distribution of means of the number
of voters who voted  (the number of voters of all candidates) in
one-percent intervals of the voter turnout $I_2(l)$ is constructed:
\begin{gather}
I_2(l) = \sum_{k} H_k(l, S_k, p^{(2)}_k), \label{javka1}
\end{gather}
where the probability $p^{(2)}_k= N_k/S_k$, $N_k$ is the total
number of voters who voted at the $k$-th precinct, $S_k$ is the
total number of voters included in the list for voting at the $k$-th
precinct,  in formula (\ref{javka1}) the integer parameter $l \in
[0, \dots, 100]$ determines the intervals of voter turnout. The
distribution of means of the number of voters (\ref{javka1})
satisfies the identity
\begin{gather}
\sum_{l=0}^{100} I_2(l) = \sum_{k} N_k .\label{sum2}
\end{gather}

The distribution of means of the number of voters who voted for
candidate $a$ in one-percent intervals of voter turnout $I_2^a(l)$
is given by the formula
\begin{gather}
I_2^a(l) = \sum_{k} p^{(a)}_k H_k(l, S_k, p^{(2)}_k) ,
\label{javka2}
\end{gather}
in formula (\ref{javka2}) the integer parameter $l \in [0, \dots,
100]$ defines the intervals of the voter turnout. The distribution
of means of the number of voters who voted for candidate $a$
(\ref{javka2}) satisfies the identity
\begin{gather}
\sum_{l=0}^{100} I_2^a(l) = \sum_{k} N^a_k . \label{sum3}
\end{gather}

To construct the distribution of the number of voters who voted for
the candidate by voter turnout in one-percent intervals
(\ref{javka2}), it is sufficient to replace coefficients at the
distributions of means $H_k(l, S_k, p^{(2)}_k)$ in formula
(\ref{javka1}). Thus, as follows from formulas (\ref{javka1}),
(\ref{javka2}), when constructing theoretical distributions of the
number of voters who voted in one-percent intervals of voter
turnout, a single model (\ref{javka2}) is used for all candidates,
which is obtained from the distributions of means of the model
(\ref{javka1}) for the number of voters of all candidates.

Theoretical and observed discrete distributions of the number of
voters who voted are based on data from precinct election
commissions (PECs).  The partition of the interval $[0, N_k]$ into
intervals corresponding to integer values $m \in [0, \dots, 100]$ is
equivalent to the following construction of the observed
distribution of the number of voters by the percentage of votes for
a candidate (the percentage of turnout) from the PEC data: the value
$m=0$ ($l=0$) corresponds to all precincts with a percentage of
votes for the candidate (a percentage of voter turnout) in the
interval $[0, 0.5]$, the value $m \in [1, \dots, 99]$ ($l \in [1,
\dots, 99]$) corresponds to all precincts with a percentage of votes
for the candidate (a percentage of voter turnout) in the interval
$[m-0.5, m+0.5]$ ($[l-0.5, l+0.5]$), the value $m=100$ ($l=100$)
corresponds to all precincts with the percentage of votes for the
candidate (the percentage of voter turnout) in the interval $[99.5,
100]$. To construct the observed distribution of the number of the
candidate's voters by percentage of votes for a candidate from the
PEC data for each percentage value $m$,  it is necessary to find the
number of the candidate's voters at all precincts with voting
results for the candidate in the interval corresponding to the given
$m$.  To construct the observed distribution of the number of the
candidate's voters by percentage of voter turnout from the PEC data
for each percentage value $l$,  it is necessary to find the number
of the candidate's voters at all precincts in the turnout interval
corresponding to the given $l$.

\section{Comparison with voting data}

\begin{figure}[!ht]
\centering
\includegraphics{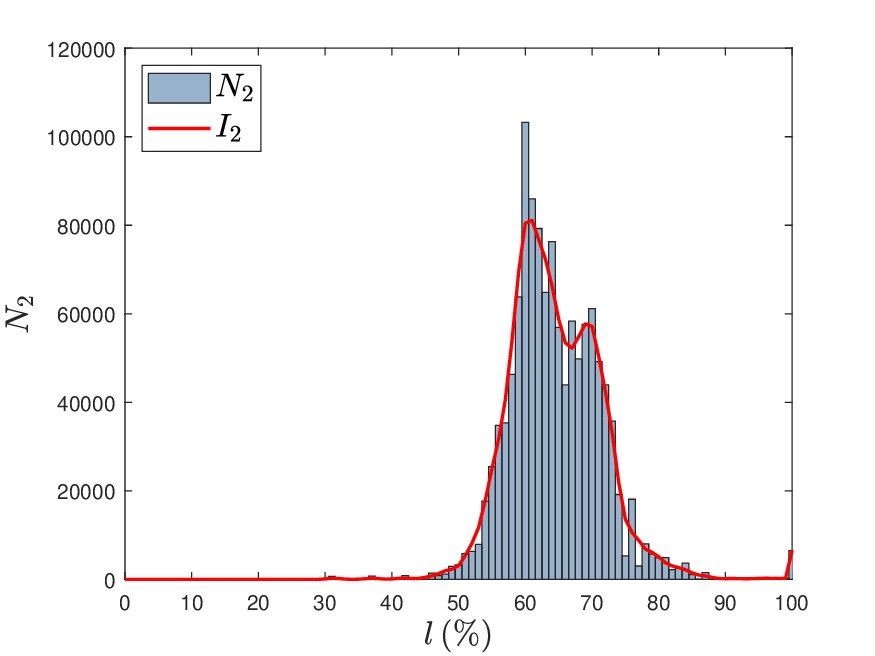}
\smallskip
\caption{The histogram shows the observed distribution of the number
of voters of all candidates $N_2(l)$ in one-percent intervals of
voter turnout according to data from precinct election commissions
of the Kemerovo Region. The number of voters of all candidates in
the one-percent turnout interval is given by the height of the
histogram column. The theoretical discrete distribution of the
number of voters of all candidates $I_2(l)$ is defined by formula
(\ref{javka1}) for integer values of the turnout percentage $l \in
[0, \dots, 100]$ and is expressed through binomial distributions.  }
\label{fig1}
\end{figure}

\begin{figure}[!ht]
\centering
\includegraphics{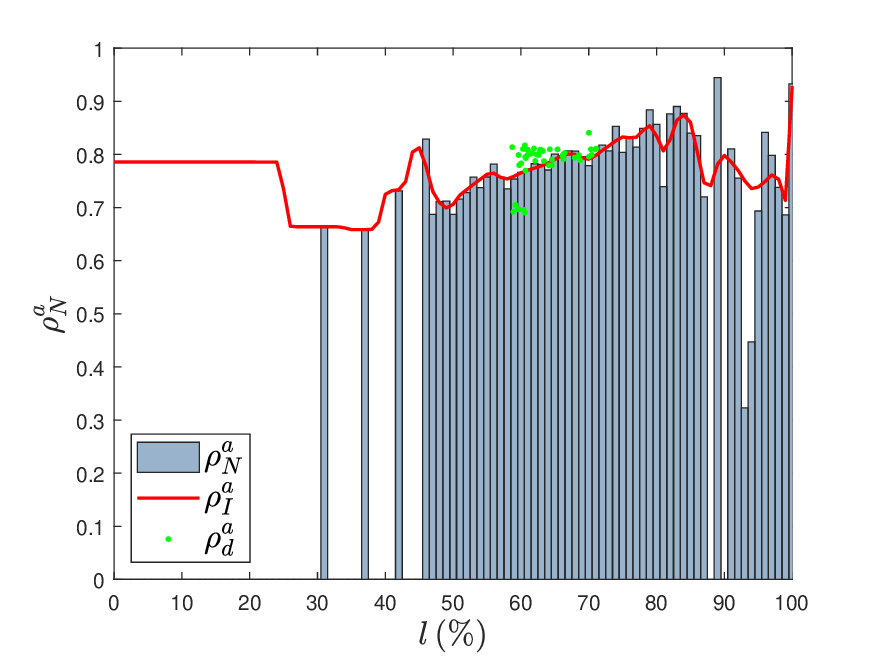}
\smallskip
\caption{ The histogram of the function $\rho^a_N(l) =
N^a_2(l)/N_2(l)$ in each column shows the ratio of the observed
number of voters of the leading candidate $N^a_2(l)$ to the observed
number of voters of all candidates $N_2(l)$ in the selected turnout
interval according to data from precinct election commissions of the
Kemerovo Region. The histogram column corresponds to the one-percent
turnout interval. The green dots show the voting results for the
districts of the Kemerovo Region: each green dot corresponds to the
average turnout percentage $l_d$ and the share of votes for the
candidate $\rho^a_d$ in one of the districts of the Kemerovo Region.
The theoretical discrete function $\rho^a_I (l) = I^a_2(l)/I_2(l)$
is the ratio of the theoretical discrete distribution of the number
of the candidate's voters $I^a_2(l)$ to the theoretical discrete
distribution of the number of voters of all candidates $I_2(l)$.
The theoretical discrete distributions  $I_2(l)$, $I^a_2(l)$ are
defined by formulas (\ref{javka1}), (\ref{javka2}) for integer
values of the turnout percentage $l \in [0, \dots, 100]$ and are
expressed through binomial distributions. } \label{fig2}
\end{figure}

\begin{figure}[!ht]
\centering
\includegraphics{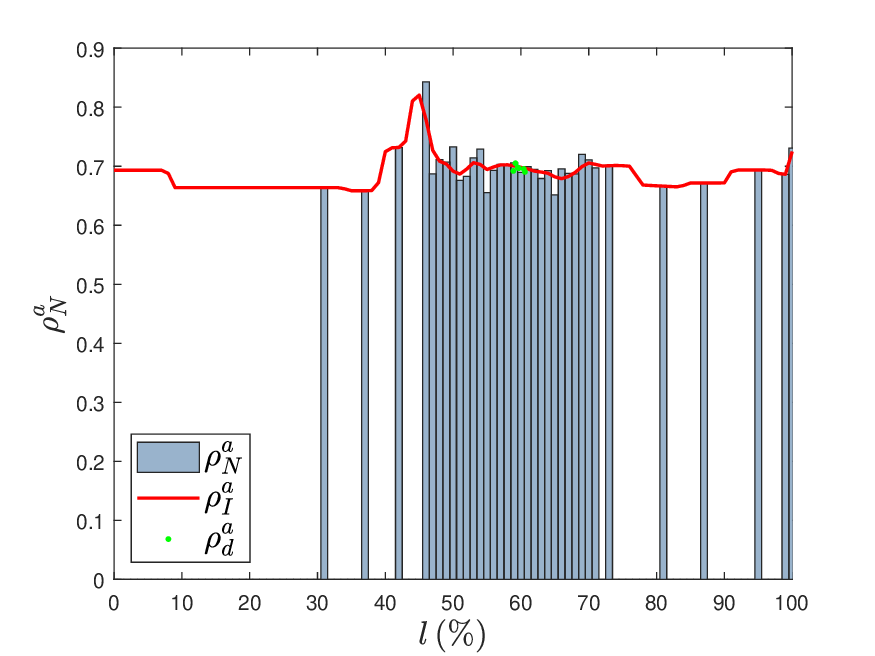}
\smallskip
\caption{ The histogram of the function $\rho^a_N(l) =
N^a_2(l)/N_2(l)$ in each column shows the ratio of the observed
number of voters of the leading candidate $N^a_2(l)$ to the observed
number of voters of all candidates $N_2(l)$ in the selected turnout
interval according to data from precinct election commissions in the
city of Novokuznetsk.
 The histogram column corresponds to the one-percent turnout interval. The green dots show the voting results for the districts of Novokuznetsk: each green dot corresponds to the average turnout percentage $l_d$ and the share of votes for the candidate $\rho^a_d$ in one of the districts of Novokuznetsk. The theoretical discrete function $\rho^a_I (l) = I^a_2(l)/I_2(l)$ is the ratio of the theoretical discrete distribution of the number of the candidate's voters $I^a_2(l)$ to the theoretical discrete distribution of the number of voters of all candidates $I_2(l)$.  The theoretical discrete distributions  $I_2(l)$, $I^a_2(l)$ are defined by formulas (\ref{javka1}), (\ref{javka2}) for integer values of the turnout percentage $l \in [0, \dots, 100]$ and are expressed through binomial distributions.  }
\label{fig3}
\end{figure}

\begin{figure}[!ht]
\centering
\includegraphics{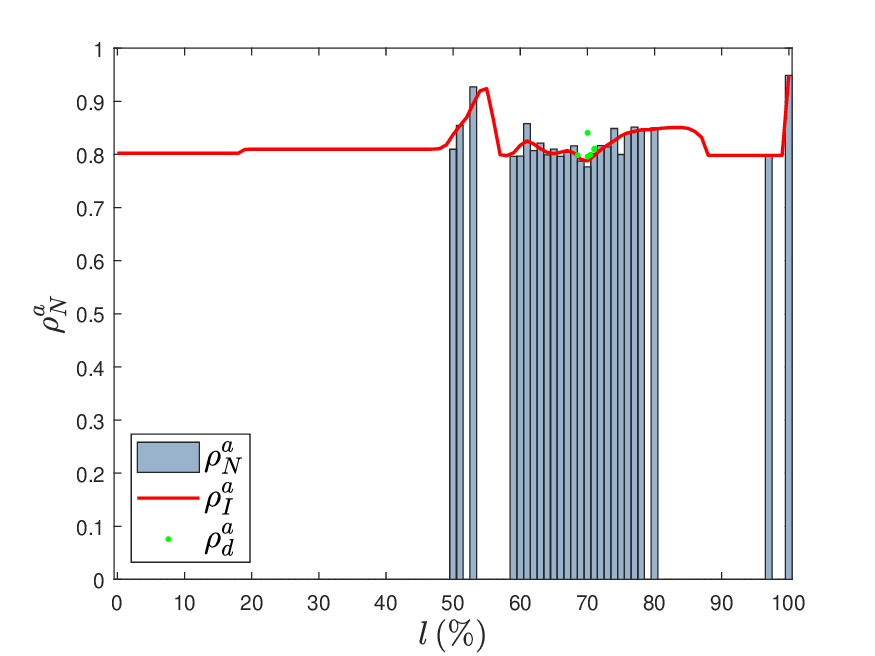}
\smallskip
\caption{ The histogram of the function $\rho^a_N(l) =
N^a_2(l)/N_2(l)$ in each column shows the ratio of the observed
number of voters of the leading candidate $N^a_2(l)$ to the observed
number of voters of all candidates $N_2(l)$ in the selected turnout
interval according to data from precinct election commissions in the
city of Kemerovo. The histogram column corresponds to the
one-percent turnout interval. The green dots show the voting results
for the districts of the city of Kemerovo: each green dot
corresponds to the average turnout percentage $l_d$ and the share of
votes for the candidate $\rho^a_d$ in one of the districts of the
city of Kemerovo. The theoretical discrete function $\rho^a_I (l) =
I^a_2(l)/I_2(l)$ is the ratio of the theoretical discrete
distribution of the number of the candidate's voters $I^a_2(l)$ to
the theoretical discrete distribution of the number of voters of all
candidates $I_2(l)$.  The theoretical discrete distributions
$I_2(l)$, $I^a_2(l)$ are defined by formulas (\ref{javka1}),
(\ref{javka2}) for integer values of the turnout percentage $l \in
[0, \dots, 100]$ and are expressed through binomial distributions.
} \label{fig4}
\end{figure}

\begin{figure}[!ht]
\centering
\includegraphics{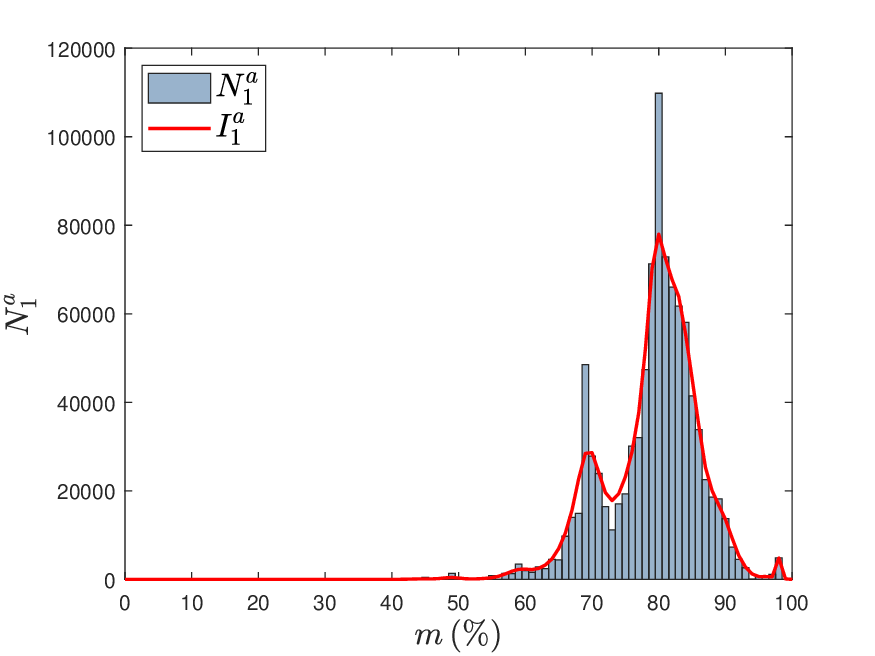}
\smallskip
\caption{ The histogram shows the distribution of the observed
number of voters for the leading candidate $N^a_1(m)$ in
one-percentage intervals of votes for the leading candidate
according to data from precinct election commissions of the Kemerovo
Region.  The number of the candidate's voters in the one-percent
interval of votes for the candidate is given by the height of the
histogram column.  The theoretical discrete distribution of the
number of the candidate's voters $I^a_1(m)$ is defined by formula
(\ref{ras1}) for integer values of the percentage of votes for the
candidate $m \in [0, \dots, 100]$ and is expressed through binomial
distributions.} \label{fig5}
\end{figure}

The results of testing the developed theoretical models and the
analysis of the voting results in the gubernatorial elections held
in September 2024 in the Kaliningrad Region of the Russian
Federation are published in \cite{Mar_eng}. Theoretical discrete
distributions of the number of voters who voted,  constructed using
probability models (\ref{ras1}), (\ref{javka1}), (\ref{javka2}),
correspond with good accuracy to the observed discrete distributions
of the number of voters constructed based on the data from the PECs
\cite{Mar_eng}.

The study \cite{Mar_eng} revealed a number of interesting features
in the statistical distributions of voting data for the 2024
gubernatorial elections in the Kaliningrad Region. Independence of
the percentage of votes for a candidate from the percentage of voter
turnout in a certain voter turnout interval means homogeneity of the
percentage of votes for a candidate in a given voter turnout
interval and the appearance of a plateau \cite{Mar_eng}. In the city
of Kaliningrad in the 2024 elections, a plateau with a constant
percentage of votes for the leading candidate was observed in a wide
voter turnout interval. The percentage of votes for a candidate
varies when considering different cities and settlements in the
region.

One of the key conclusions of the study conducted in
Ref.\cite{Mar_eng} is that the homogeneity of voting at low voter
turnout and the presence of a plateau in the Kaliningrad Region,
corresponding to the city of Kaliningrad, does not imply homogeneity
of voting at any voter turnout in the Kaliningrad Region.

It is interesting to conduct a qualitative comparison of electoral
voting with a well-known effect in physics - the quantum Hall effect
\cite{Hall_eng}. In the quantum Hall effect, plateaus of the
non-diagonal, Hall part of the resistance are experimentally
observed in various intervals of change of the external magnetic
field, which leads to a stepwise pattern of change of the Hall
resistance as the external magnetic field is varied. At each
observed step, the Hall resistance can be considered homogeneous in
terms of the values of the external magnetic field corresponding to
the considered step of the Hall resistance. Thus, both in the
electoral voting and in systems with the quantum Hall effect,
plateaus are observed; by formally replacing the percentage of votes
for a candidate with the Hall resistance and simultaneously
replacing the percentage of voter turnout with an external magnetic
field, it is possible to move from one system to the other.

Let us construct the distribution of voting results in one-percent
intervals of turnout and votes for the leading candidate I.V.
Seredyuk in the gubernatorial elections held in September 2024 in
the Kemerovo Region of the Russian Federation.

For the sake of convenience of the notations on the graphs, we will
assume that the leading candidate in the 2024 gubernatorial
elections in the Kemerovo Region is candidate $a$. Let $N^a_1(m)$,
$m \in [0, \dots, 100]$, be the observed discrete distribution of
the number of voters who voted for candidate $a$ in one-percent
intervals of votes for the candidate. Let $N^a_2(l)$, $l \in [0,
\dots, 100]$, be the observed discrete distribution of the number of
voters who voted for candidate $a$ in one-percent intervals of voter
turnout. Let $N_2(l)$, $l \in [0, \dots, 100]$, be the observed
discrete distribution of the number of voters of all candidates in
one-percent intervals of voter turnout. The observed discrete
distributions of the number of voters who voted in one-percent
intervals of votes for a candidate $N^a_1(m)$, $m \in [0, \dots,
100]$, and the number of voters who voted in one-percent intervals
of turnout $N_2(l)$, $N^a_2(l)$, $l \in [0, \dots, 100]$, are
constructed by summing the number of voters who voted at all
precincts that fall within the corresponding one-percent intervals
according to the PEC data. The theoretical distributions of the
number of voters who voted in one-percent intervals of votes for a
candidate $I^a_1(m)$, $m \in [0, \dots, 100]$, and one-percent
intervals of voter turnout $I_2(l)$, $I^a_2(l)$, $l \in [0, \dots,
100]$, are constructed using formulas (\ref{ras1}) - (\ref{sum3}).
Let us introduce discrete functions $\rho^a_N (l) \equiv
N^a_2(l)/N_2(l)$ and $\rho^a_I (l)\equiv I^a_2(l)/I_2(l)$. Discrete
functions $N^a_1(m)$, $N^a_2 (l)$, $N_2(l)$, $\rho^a_N (l)$ are
shown as blue histograms on the graphs, theoretical discrete
functions $I^a_1(m)$, $I^a_2(l)$, $I_2(l)$, $\rho^a_I (l)$ are shown
in red. Let us introduce $\rho^a_d \equiv (\sum_{k\in K_d}
N^a_k)/(\sum_{k\in K_d} N_k)$, $l_d \equiv 100 (\sum_{k\in K_d}
p^{(2)}_k)/ (\sum_{k\in K_d} 1)$, where $K_d$ is the set of
precincts in district $d$. The voting results of individual
districts are shown as green dots on the graphs.

Kemerovo Region is characterized by two peaks on the distribution
graph [number of voters]/[turnout] $N_2 (l)$ (Fig.\ref{fig1}). The
right peak with 70\% turnout corresponds to voting in the city of
Kemerovo, the left peak with 60\% turnout corresponds to voting in
the remaining districts of the Kemerovo Region. The voting result
for the Kemerovo Region is heterogeneous in terms of voter turnout
(Fig. \ref{fig2}),  the percentage of votes for the candidate
depends on voter turnout. The voting results for individual
districts are shown as green dots in Fig.\ref{fig2}, where each
green dot with coordinates $(l_d, \rho^a_d)$ shows the voting result
for candidate $\rho^a_d$ in district $d$ with an average turnout for
district $l_d$. In the cities of Novokuznetsk and Kemerovo, the
voting is homogeneous, with plateaus observed in a wide range of
voter turnout, where the percentage of votes for the candidate does
not depend on turnout (Fig.\ref{fig3}, Fig.\ref{fig4}).

Kemerovo Region is characterized by two peaks on the distribution
graph [number of voters]/[percentage of votes for candidate] $N^a_1
(m)$ (Fig.\ref{fig5}). The lower group of green dots in
Fig.\ref{fig2} represents the districts of the city of Novokuznetsk,
grouped around 69\% of votes for the candidate and corresponds to
the left peak in Fig.\ref{fig5}. The upper group of green dots in
Fig.\ref{fig2} represents districts of the Kemerovo Region outside
the city of Novokuznetsk, grouped around 80\% of votes for the
candidate and corresponds to the right peak in Fig.\ref{fig5}. The
percentage of votes for the candidate (69\%), corresponding to the
left peak in the distribution $N^a_1 (m)$ in Fig.\ref{fig5},
coincides with good accuracy with the average value of 69.7\% of
votes for the candidate on the plateau of the function $\rho^a_N
(l)$ for the city of Novokuznetsk in the turnout range $47\% - 73\%$
(Fig.\ref{fig3}). The percentage of votes for the candidate (80\%),
corresponding to the right peak in the distribution $N^a_1 (m)$ in
Fig.\ref{fig5}, coincides with good accuracy with the average value
of 80.89\% of votes for the candidate on the plateau of the function
$\rho^a_N (l)$ for the city of Kemerovo in the turnout range $59\% -
75\%$ (Fig.\ref{fig4}).

Peaks at 60\%, 64\% and 70\% turnout on the graph of the
distribution [number of voters]/[turnout] $N_2 (l)$ in Kemerovo
Region (Fig.\ref{fig1}) have virtually no effect on the result of
voting for a candidate at these percentages of votes, which follows
from the graph of the function $\rho^a_N (l)$ ([the quotient of the
number of voters of the candidate to the total number of voters who
voted]/[turnout])  in Fig.\ref{fig2}: in the vicinity of 60\%, 64\%
and 70\% turnout on the graph of the function $\rho^a_N (l)$ there
are no sharp jumps. A small number of voters at precincts with
turnout less than 46\% and more than 87\% on the $N_2 (l)$
distribution graph (Fig.\ref{fig1}) leads to sharp changes in the
theoretical functions $\rho^a_I (l)$ in Fig.\ref{fig2} for turnout
less than 46\% and more than 87\%.

In the city of Kemerovo, 284292 voters took part in the voting at
205 precincts, in the city of Novokuznetsk, 226718 voters took part
in the voting at 203 precincts, in total, 1210940 voters took part
in the voting at 1562 precincts in the Kemerovo Region.

\section{Conclusions}

In this paper, new theoretical probability models for calculating
discrete distributions of the number of voters who voted in
one-percentage intervals of votes for a candidate and one-percentage
intervals of voter turnout are developed and introduced into
scientific circulation. Within the framework of the developed
probability models, new formulas (\ref{ras1}), (\ref{javka1}),
(\ref{javka2}) are derived for the discrete distribution of means of
the number of voters in one-percent intervals of votes for a
candidate, the discrete distribution of means of the number of
voters who voted in one-percent intervals of the voter turnout, and
the discrete distribution of means of the number of voters who voted
for a candidate in one-percent intervals of the voter turnout,
respectively. All constructed theoretical discrete distributions of
means are expressed through binomial distributions. All theoretical
distributions in one-percent intervals of voter turnout are
constructed using a single set of distributions of means for all
candidates. The sum over all values of the distribution for the
number of voters who voted for a candidate is identical to the total
number of voters who voted for the candidate (identities
(\ref{sum1}) and (\ref{sum3})).

In the developed probability models, the theoretical discrete
distribution of the number of voters is the result of summing up the
contributions from all precincts, with the contribution from a
precinct expressed through a separate binomial distribution. The
contribution to the distribution of the number of voters at a given
percentage of votes for a candidate is provided by both the
precincts with a given percentage of votes for the candidate and the
precincts with higher and lower percentages of votes for the
candidate. Similarly, the contribution to the distribution of the
number of voters at a given percentage of voter turnout is provided
by both the precincts with a given percentage of voter turnout and
the precincts with higher and lower percentages of voter turnout.

In the proposed probability models for finding theoretical discrete
distributions of the number of voters, decompositions have been
performed in terms of discrete distributions of means $H_k(m, N_k,
p^{(a)}_k)$ in formula (\ref{ras1}) or $H_k(l, S_k, p^{(2)}_k)$ in
formulas (\ref{javka1}),(\ref{javka2}). The discrete distribution of
means $H_k(m, N_k, p^{(a)}_k)$, $m \in [0, \dots, 100]$, is
determined by voting at a precinct $k$ and is expressed through the
binomial distribution $P(m_1, N_k, p^{(a)}_k)$, where $m_1\in [0,
\dots, N_k]$. The discrete distribution of means $H_k(l, S_k,
p^{(2)}_k)$, $l \in [0, \dots, 100]$, is determined by voting at a
precinct $k$ and is expressed through the binomial distribution
$P(l_1, S_k, p^{(2)}_k)$, where $l_1 \in [0, \dots, S_k]$.

The theoretical approach proposed in this paper yields the
expectation value of the number of voters who voted in each
percentage interval of votes for a candidate (\ref{ras1}) or voter
turnout (\ref{javka1}), (\ref{javka2}). The theoretical distribution
$I^a_1(m)/\sum_k N^a_k$ is the probability distribution of voters of
candidate $a$ by the percentage of votes for candidate $a$ (identity
(\ref{sum1})). The theoretical distribution $I_2(l)/\sum_k N_k$ is
the probability distribution of voters of all candidates by turnout
percentage (identity (\ref{sum2})). The theoretical distribution
$I^a_2(l)/\sum_k N^a_k $ is the probability distribution of voters
of candidate $a$ by turnout percentage (identity (\ref{sum3})).

The results of the probability models (\ref{ras1}), (\ref{javka1}),
(\ref{javka2}) coincide with good accuracy with the statistical
results of voting in the 2024 gubernatorial elections in the
Kaliningrad Region of the Russian Federation \cite{Mar_eng}.

This paper presents the observed and theoretical distributions of
voting results in the 2024 gubernatorial elections in the Kemerovo
Region of the Russian Federation. The results of the probability
models (\ref{ras1}), (\ref{javka1}), (\ref{javka2}) coincide with
good accuracy with the statistical results of voting in the 2024
gubernatorial elections in the Kemerovo Region of the Russian
Federation. Voting in the Kemerovo Region is heterogeneous, the
percentage of votes for the leading candidate depends on voter
turnout (Fig.\ref{fig2}). In the cities of Novokuznetsk and
Kemerovo, voting is homogeneous, does not depend on turnout in a
wide range of voter turnout, while the results of voting for the
leading candidate in Novokuznetsk and Kemerovo differ and determine
the height of the observed plateaus (Fig.\ref{fig3},
Fig.\ref{fig4}). The percentage of votes for a candidate
corresponding to a single peak in the distribution $N^a_1 (m)$ in
Fig.\ref{fig5} coincides with good accuracy with the height of the
corresponding plateau (equal to the average percentage of votes for
the candidate in the turnout range corresponding to the plateau) of
the function $\rho^a_N (l)$  in Fig.\ref{fig3} or Fig.\ref{fig4}.

The proposed models make it possible to study the structure of
heterogeneities of the voting conducted for a selected country,
region or city. It is interesting to study changes in the structure
of electoral heterogeneity in the same region over a long period of
time in order to identify the underlying patterns that determine the
structure of electoral heterogeneity in a country, region, or city.
A significant deviation from the standard pattern of elections in a
region will be a signal of changes that have occurred, requiring an
analysis of the socio-political shifts that have occurred and/or
changes in the socio-economic situation in the region.

Establishing the relationship between emerging heterogeneities and
socio-economic and other external factors will provide an
opportunity to obtain information about the socio-economic situation
and the mood of citizens of a particular country, region, city or
district of a particular city from an analysis of the voting
results.

\end{document}